\documentclass[aps,prb,twocolumn,superscriptaddress,reprint]{revtex4-2}

\makeatletter
\def\@bibdataout@aps{
 \immediate\write\@bibdataout{
  @CONTROL{
   apsrev42Control
   \longbibliography@sw{
    ,author="08",editor="1",pages="1",title="0",year="1"
   }{
    ,author="08",editor="1",pages="1",title="",year="1"
   }
  }
 }
 \if@filesw
  \immediate\write\@auxout{\string\citation{apsrev42Control}}
 \fi
}
\makeatother

\usepackage[T1]{fontenc}
\usepackage{microtype}
\usepackage{amsmath, amssymb}
\usepackage{bm}
\usepackage{physics}
\usepackage{graphicx}
\usepackage{xcolor}
\usepackage{booktabs}
\usepackage{mathtools}
\usepackage[normalem]{ulem} 

\usepackage[
  colorlinks=true,
  linkcolor=blue!70!black,
  citecolor=blue!70!black,
  urlcolor=blue!70!black
]{hyperref}
\usepackage{cleveref}

\begin{document}

\title{Strong Andreev spin-photon coupling in planar germanium}

\author{Devashish Shah}
\thanks{Equal contribution, author order settled via coin toss}
\thanks{corresponding authors: devashish.shah@ista.ac.at, giorgio.fabris@ista.ac.at}
\affiliation{ISTA, Institute of Science and Technology Austria, Am Campus 1, 3400 Klosterneuburg, Austria}

\author{Giorgio Fabris}
\thanks{Equal contribution, author order settled via coin toss}
\thanks{corresponding authors: devashish.shah@ista.ac.at, giorgio.fabris@ista.ac.at}
\affiliation{ISTA, Institute of Science and Technology Austria, Am Campus 1, 3400 Klosterneuburg, Austria}

\author{Kristen W. Léonard}
\affiliation{ISTA, Institute of Science and Technology Austria, Am Campus 1, 3400 Klosterneuburg, Austria}

\author{Kevin Roux}
\affiliation{ISTA, Institute of Science and Technology Austria, Am Campus 1, 3400 Klosterneuburg, Austria}

\author{Afonso De Cerdeira Oliveira}
\affiliation{L-NESS, Physics Department, Politecnico di Milano, via Anzani 42, 22100 Como, Italy}

\author{Giovanni Isella}
\affiliation{L-NESS, Physics Department, Politecnico di Milano, via Anzani 42, 22100 Como, Italy}

\author{Georgios Katsaros}
\affiliation{ISTA, Institute of Science and Technology Austria, Am Campus 1, 3400 Klosterneuburg, Austria}

\begin{abstract}

In the presence of spin–orbit interaction (SOI), an Andreev bound state with odd occupancy can carry a spin-dependent supercurrent, enabling fast readout and long-range coupling of Andreev spins. A promising platform for Andreev spin physics is germanium (Ge) as it combines weak hyperfine interaction, which favours long spin coherence times, with proximity-induced superconductivity.
However, the spin-dependent supercurrent on which both readout and coupling rely has so far not been observed in planar Ge, and theoretical studies suggest that strain strongly suppresses it. To overcome this challenge, we define a proximitized quantum dot in an ultra-shallow Ge quantum well and embed it in a high-impedance granular aluminum resonator. Microwave spectroscopy resolves spin-split Andreev levels whose flux and magnetic-field dependence reveal an effective SOI comparable to that of state-of-the-art III-V devices. Tuning the spin transition into resonance with the resonator, we demonstrate strong, tunable coupling between a hole Andreev spin in a single quantum dot and a microwave photon, with $g/2\pi$ = 38 MHz exceeding both the resonator and spin linewidths. These results lay the groundwork for the realization of Andreev spin qubits in Ge and their long-distance coupling.
\end{abstract}

\maketitle

\section*{Introduction}
Andreev bound states (ABSs) are discrete fermionic states that mediate the Josephson coupling between two superconductors separated by a normal region~\cite{PITAVIDAL20271}. Encoding and manipulating quantum information in the spin degree of freedom of a singly occupied ABS defines the Andreev spin qubit (ASQ) \cite{Chtchelkatchev_2003, Padurariu_2010}. Crucially, spin–orbit interaction (SOI) makes the supercurrent carried by the ABS spin-dependent, directly linking the spin state to a macroscopic superconducting circuit \cite{Tosi_2019}. ASQs in III--V nanowires \cite{Hays_2021, PitaVidal_2023} have already shown how these hybrid qubits combine the long-range coupling \cite{PitaVidal_2024} and fast readout of circuit quantum electrodynamics with the fast operation and small footprint of spin qubits. However, their coherence times remain short, limited by the hyperfine interaction with the nuclear-spin bath of III--V hosts \cite{PitaVidal_2023, Hays_2021}. Germanium (Ge), with weak hyperfine interaction and potential for isotopic purification \cite{Zeng_2026, Moutanabbir_2024}, is one of the few platforms where both long-lived hole spin qubits \cite{Hendrickx_2024} and a robust proximity effect \cite{Fabris_2026, Lakic_2025, Valentini_2024, Hendrickx_2019} have been realized, making it ideally suited to host ASQs.

\begin{figure*}[!t]
    \centering
    \includegraphics{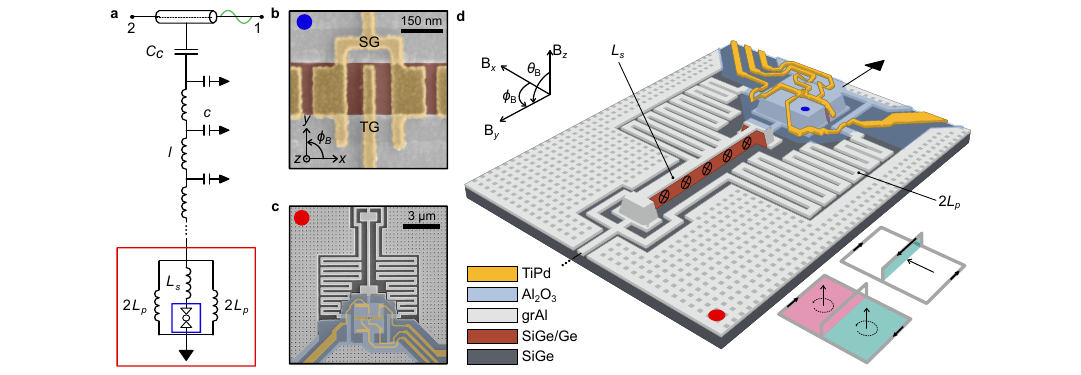}
    \caption{ 
    \textbf{Device and readout. a.} Circuit schematic of the QDJJ embedded in the superconducting readout resonator. The CPW resonator is depicted as a distributed transmission line with inductance and capacitance per unit length $l \approx 0.346~\text{nH}/\mu$m and $c \approx 0.136~\text{fF}/\mu$m respectively, corresponding to a characteristic impedance $Z_0=\sqrt{l/c}\approx1.6~\text{k}\Omega$. It couples to the feedline through a coupling capacitance $C_c \approx 2~\text{fF}$ and is terminated to ground by a superconducting double-loop (red box). The two outer arms of the loop each have an inductance $2L_p \approx 13.8$nH, while the central arm, of inductance $L_s \approx 2.42$nH, is in series with the QDJJ (blue box).  \textbf{b.} False-colored SEM of the QDJJ. The grAl, used as the superconductor for the resonator and for the contacts to the Ge QW, is shown in light gray; the TiPd gates defining the QD are shown in yellow; the unetched Ge/SiGe heterostructure is shown in red. \textbf{c.} False-colored SEM image of the resonator termination. The oxide layer below the QD gates is shown in light blue. \textbf{d.} 3D schematic of the resonator termination shown in c, highlighting the height difference between the resonator plane and the central arm of the double-loop. This realizes a gradiometric design, enabling the QDJJ to be phase-biased with an in-plane magnetic field $B_x$. The thickness of the layers is not to scale. Inset (bottom right): flux threading the double-loop. Colors indicate the sign of the phase drop across the central arm produced by the flux through each area. For an out-of-plane field (left), the same flux threads both halves of the loop, but their contributions to the phase drop over the central arm have opposite signs and cancel. For an in-plane field (right), only the vertical area set by the height step of the central arm is threaded, producing a net phase bias across the QDJJ.}
   
    \label{fig:fig1}
\end{figure*}

\begin{figure*}[t]
    \centering
    \includegraphics{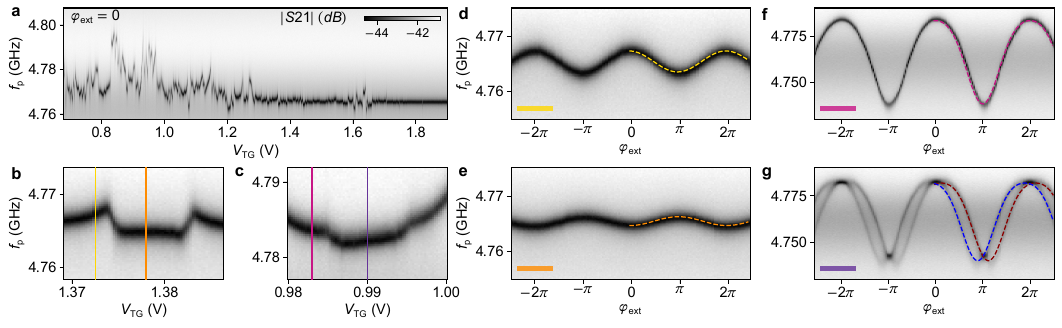}
    \caption{
    \textbf{Zero-field QD parity measurements with single-tone spectroscopy. a.}  Magnitude of the transmitted signal, |$S_\mathrm{21}$|, as a function of gate voltage ($V_\mathrm{TG}$) and probe frequency ($f_\mathrm{p}$) at $\varphi_\mathrm{ext} = 0$ and side gate $V_\mathrm{SG}$ = 4.0 V over a wide gate voltage range. We tune from a weakly tunnel-coupled regime, at high $V_\mathrm{TG}$ values (> 1.3 V), to a strongly tunnel-coupled regime at lower $V_\mathrm{TG}$.
    \textbf{b, c.} Same as a, around two pairs of charge transitions in the weak (b, $V_\mathrm{SG} = 4.0$~V) and strong (c,
    $V_\mathrm{SG} = 3.8$~V) tunnel coupling regimes. \textbf{d-g.} |$S_\mathrm{21}$| vs $\varphi_\mathrm{ext}$ and $f_\mathrm{p}$ at the $V_\mathrm{TG}$ values indicated in c and b.
    The dashed lines overlaying the data are fits to Eqs.~\ref{eq:res_frequency}--\ref{eq:energy_phase_0field} of the resonance frequency dispersion, yielding $E_\mathrm{S}$ = 116 MHz (d) and 1.334 GHz (f), $E_\mathrm{D}$ = -49 MHz (e) and 1.163 GHz (g),  $E_\mathrm{SO}$ = 0 (e) and 440 MHz (g). For the fits shown in panels f and g we included in Eq.\ref{eq:energy_phase_0field} a second harmonic with an amplitude of 4$\%$ of the first harmonic.} 
    \label{fig:fig2}
\end{figure*}

\begin{figure*}[t]
    \centering
    \includegraphics[width=\linewidth]{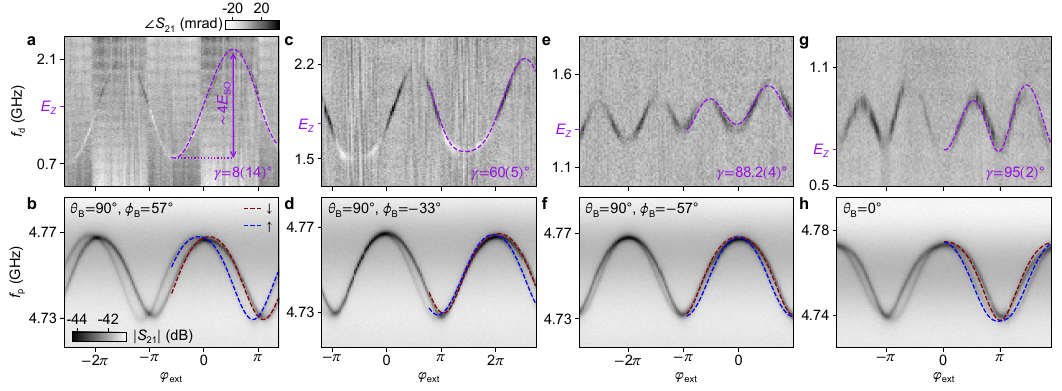}
    \caption{
    \textbf{Single and two-tone spectroscopy with Zeeman field.}
   \textbf{a,c,e,g.} Two-tone spectroscopy, showing the phase of the transmitted probe signal, $\angle S_{21}$, as a function of the drive frequency $f_\mathrm{d}$ and of $\varphi_\mathrm{ext}$, after subtracting the mean over $f_\mathrm{d}$ at each
$\varphi_\mathrm{ext}$. \textbf{b,d,f,h.} Corresponding single-tone spectroscopy, showing $|S_{21}|$ as a function of the probe frequency $f_\mathrm{p}$ and of $\varphi_\mathrm{ext}$. Each column corresponds to one field direction, given by the polar and azimuthal angles $(\theta_\mathrm{B}, \phi_\mathrm{B})$ in the top left of the single-tone panels. The field magnitude is $|\bm{B}| = 150$~mT in the first three columns and $20$~mT in the last. Measurements were performed in the same charge occupation as in Fig.\ref{fig:fig2}g, but at a different gate configuration, for which a zero-field fit gives $E_D/h = 1.109$~GHz and $E_\mathrm{SO}/h = 347$~MHz. In the two-tone panels, the dashed purple curve is a fit of $f_\mathrm{s}(\varphi_\mathrm{ext})$ to Eq.\ref{eq:fs}, shown over one flux period; the fitted angle $\gamma$ between $\bm{E}_Z$ and $\hat{\bm{n}}_\mathrm{SO}$ is given in the bottom right, and the fitted Zeeman energy is indicated by $E_Z$ on the $f_\mathrm{d}$ axis. In the single-tone panels, the dashed lines are the predicted resonator frequencies for the two spin states, calculated from the resonator--QD model in the dispersive limit (Supplementary Information) using $E_Z$ and $\gamma$ from the two-tone fits together with $E_D$ and $E_\mathrm{SO}$ from the zero-field fit. They are shifted along the frequency axis to account for the field-induced change of the kinetic inductance, and therefore of the bare resonator frequency.} 
    \label{fig:fig3}
\end{figure*}

\begin{figure*}[t]
    \centering
    \includegraphics{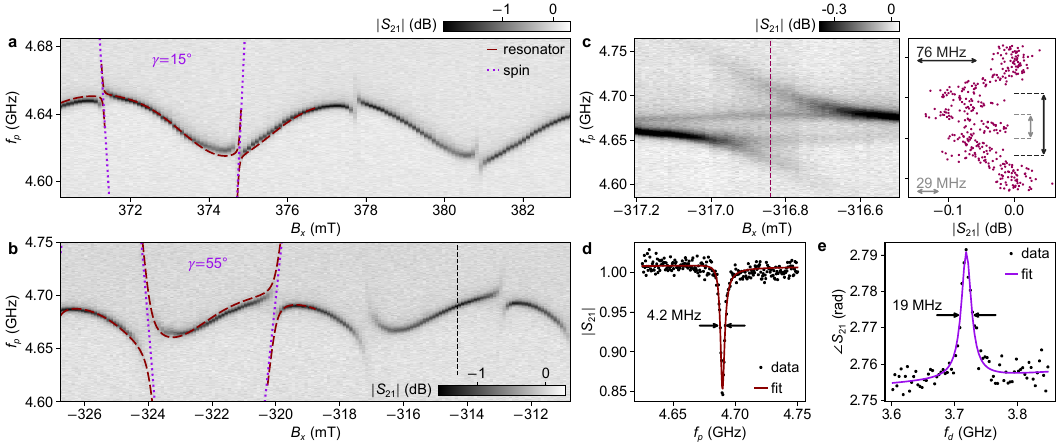}
    \caption{
    \textbf{Spin--photon coupling.}
    \textbf{a.} Single-tone measurement of $|S_{21}|$ as a function of $f_\mathrm{p}$ and $B_x$,
    after subtracting a reference trace taken without the resonator dip in the $f_p$ window. The small
    sweep of $B_x$ tunes the flux through the loop. The average applied field is
    $|\bm{B}| = 435$~mT along $\theta_\mathrm{B} = 90^\circ$, $\phi_\mathrm{B} = -30^\circ$, corresponding
    to an angle $\gamma = 15^\circ$ between $\bm{E_Z}$ and $\hat{\bm{n}}_\mathrm{SO}$, extracted from a fit of
    $f_\mathrm{s}(\varphi_\mathrm{ext})$ at $|\bm{B}| = 200$~mT in the same direction. The dashed dark red line is a prediction from the resonator--spin model (Supplementary Information), and the dotted purple line shows
    the corresponding spin transition frequency $f_\mathrm{s}$. All model parameters are measured
    independently: $E_D$, $E_\mathrm{SO}$ and the second-harmonic coefficients come from the
    zero-field single-tone fit; $E_Z$ and $\gamma$ come from the two-tone fit at lower field,
    with $E_Z$ scaled linearly to the field of the measurement; the flux period and the bare
    resonator frequency come from a measurement in the neighboring even charge state at the
    same field. Only the flux offset is adjusted by hand.
    \textbf{b.} Same as a, for an average applied field $|\bm{B}| = 320$~mT along
    $\theta_\mathrm{B} = 85^\circ$, $\phi_\mathrm{B} = 180^\circ$, corresponding to $\gamma = 55^\circ$, extracted from a fit of $f_\mathrm{s}(\varphi_\mathrm{ext})$ at
    $|\bm{B}| = 100$~mT.
    \textbf{c.} Zoomed-in measurement of b, acquired with ten times more averaging, showing the avoided crossing between the resonator and the spin transition. Right: linecut of $|S_{21}|$ at $f_\mathrm{s}(\varphi_\mathrm{ext})=f_\mathrm{r}(\varphi_\mathrm{ext})$ (dashed magenta line). The outer
    dips are split by $2g/2\pi = 76$~MHz. The inner pair, split by 29~MHz, is close to the
    $2(\sqrt{2}-1)g/2\pi \approx 31$~MHz expected for transitions between the first and second
    excitation manifolds of the Jaynes--Cummings ladder \cite{Fink_2008} (Supplementary Information).
    \textbf{d.} Linecut of b at $B_x = -314.3$~mT (dashed black line), showing the resonator away from the anticrossings. The solid dark red line is a fit to a notch-type resonator model, yielding $\kappa/2\pi = 4.2\pm0.2$~MHz. The arrows indicate the resonance full width at half maximum (FWHM).
    \textbf{e.} Two-tone spectroscopy of the spin transition:  
    $\angle S_{21}$ as a function of $f_\mathrm{d}$, measured where $|\partial f_\mathrm{s}/\partial\varphi_\mathrm{ext}|$ is close to its maximum value, and at $\approx -98$~dBm drive power at the sample. The field is applied in the same direction as in \textbf{b}, but at a lower magnitude ($|\bm{B}| \approx 250$~mT). A Lorentzian fit (solid purple line) gives a spin-transition FWHM of $19.0\pm1.5$~MHz.
    }
    \label{fig:fig4}
\end{figure*}

In planar Ge, transport spectroscopy of proximitized quantum dots (QDs) has revealed gate-tunable Yu--Shiba--Rusinov (YSR) states \cite{Lakic_2025, Fabris_2026}, with spin splittings exceeding $12\,\mathrm{GHz}$ \cite{Fabris_2026}. Yet microwave spectroscopy of few-channel weak links \cite{tenKate_2025, Hinderling2024} and QD Josephson junctions (QDJJs) \cite{ruggiero2026} has not resolved the spin degree of freedom of the odd-parity ground state. Theoretical work attributes this to strain, which suppresses the spin dependence of the Fermi velocity near the valence-band edge of Ge quantum wells (QWs)~\cite{Coppini_2026, delvecchio2026, vivrekar2026gatetunablespinsplitting}.
In ultra-shallow QWs, however, experiments report a large Rashba SOI~\cite{Mizokuchi_2017}, which is predicted to yield such a spin dependence at finite density~\cite{PhysRevB.53.10858}. Moreover, the spin-orbit splitting of an Andreev level is not set by the intrinsic SOI alone~\cite{plautz2026, Tosi_2019, Arno_spin_2023}. In QDJJs, it emerges from the interplay of spin-flip tunneling, the orbital spectrum of the dot, the charging energy, the superconducting gap and the tunnel couplings, so that the same device can show both a large phase-dependent spin splitting and its complete quenching \cite{Arno_spin_2023}. This suggests that an appropriate choice of heterostructure, tailored device design, and tuning can enable sizable spin-orbit splitting of Andreev levels in Ge.\\
Here, we engineer a hybrid Ge device to enhance both the spin-orbit splitting and its visibility in a microwave circuit. First, we choose an ultra-shallow QW, where strong vertical electric fields are expected to strengthen the Rashba SOI \cite{Mizokuchi_2017}.
Second, we use granular aluminum (grAl) as the superconductor \cite{Levy-Bertrand_2019, Deutscher_1973, Cohen_1968}, whose high kinetic inductance yields a high-impedance resonator \cite{Janik_2025, Grunhaupt_2019, Maleeva_2018} that boosts the dot-resonator coupling. 
Together, grAl and the ultra-shallow QW provide a hard induced superconducting gap in Ge that is resilient to magnetic fields in all spatial directions \cite{Fabris_2026, Janik_2025, Borisov_2020}. Embedding a QDJJ in the resonator, we perform parity spectroscopy in two distinct tunnel coupling regimes. For weak tunnel coupling, we observe $\pi$-junction behavior when the dot has an odd number of holes. In the strong tunnel coupling regime, we resolve a spin-orbit-split doublet ground state (GS) at zero magnetic field, consistent with an effective spin-orbit field arising from spin-flip tunneling to the leads. At finite field we study the interplay between Zeeman and spin--orbit fields and demonstrate strong tunable spin-photon coupling between the QD and the resonator, a key ingredient for coupling distant spin qubits \cite{PRXQuantum.6.010308, PitaVidal_2024}.

\section*{Results}

\subsection*{Quantum dot readout circuit}

We study a QDJJ embedded in a high-impedance grAl superconducting resonator with characteristic impedance $Z_0\approx1.6\,\mathrm{k\Omega}$, shown schematically in Fig.\ref{fig:fig1}a. An ultra-shallow Ge QW proximitized by grAl, similar to Ref.~\cite{Fabris_2026}, forms the leads of the QDJJ. A side gate (SG) is used to electrostatically define the QD region, and a top gate (TG) tunes the electrochemical potential of the dot and its coupling to the leads (Fig.\ref{fig:fig1}b). The QDJJ sits in the central arm of a gradiometric SQUID loop (Fig.\ref{fig:fig1}c,d), whose two outer arms are inductive meanders made of 180~nm-wide grAl strips, placed on SiGe where the heterostructure is etched 40~nm deep. Sections of the central arm, containing the QDJJ and a 6~$\mu$m-long grAl strip, lie on raised mesa regions. The resulting height difference gives the loop an effective area of 0.5~$\mu$m$^2$ threaded by an in-plane magnetic
field, which we use for flux biasing (inset of Fig.\ref{fig:fig1}d). The gradiometric design, in turn, cancels currents in the central arm induced by uniform out-of-plane fields, reducing the sensitivity to flux noise. The double-loop terminates a grAl coplanar waveguide (CPW) forming a $\lambda/4$  resonator.
At zero external magnetic field, the frequency of the resonator is (Supplementary Information): 
\begin{align}
\label{eq:res_frequency}
    f_{\text{r}} \simeq f^0_{\text{r}}\left[1
    + \frac{L_p^2}{2(L_r+L_p)}\cdot
      \frac{1}{\varphi_0^2}\,\partial_\varphi^2E_\text{QD}(\varphi)\Big|_{\varphi=\varphi_\text{ext}}\right]
\end{align}
where $f_\text{r}^0$ is the bare resonator frequency, $L_\text{r}$ is the effective lumped inductance of the CPW resonator, $L_p$ is the inductance parallel to the QDJJ, $\varphi$ is the superconducting phase difference across the leads of the QDJJ, $\varphi_0=\hbar/2e$ the flux quantum, and $E_\text{QD}(\varphi)$ is the QDJJ energy-phase relation. Eq.\ref{eq:res_frequency} holds to first order in $L_p/|L_J|$ ($\ll1$), where $L_J=\varphi_0^2/\partial_\varphi^2E_\text{QD}$. 
For a QDJJ with spin-flip tunneling to the leads, $E_\text{QD}(\varphi)$ can be reduced to \cite{Padurariu_2010}:
\begin{equation}
\label{eq:energy_phase_0field}
E_{QD}(\varphi){=}
\begin{cases}
{-}E_S\cos\varphi & \text{singlet GS},\\[2mm]
\begin{aligned}[t]
    {-}E_D\cos\varphi\,\mathbb{I}
    &{+}E_\text{SO}\sin\varphi\,\hat{\bm{\bm{n}}}_\text{SO}{\cdot}\bm{\sigma}
\end{aligned}
& \text{doublet GS,}
\end{cases}
\end{equation}
where $E_{S(D)}$ is the conventional Josephson energy for the singlet (doublet) GS, $E_\text{SO}$ is the spin-dependent contribution to the Josephson energy arising from spin-flip tunneling, $\bm{\sigma}$ is the vector of Pauli matrices and $\bm{\hat{n}}_\text{SO}$ is the unit vector pointing along the effective spin-orbit field. Hence, $f_\text{r}$ depends on the parity and spin of the QD, with the readout sensitivity depending on $L_p$ and the participation ratio $\eta \coloneq L_p/(L_p+L_r)$. We choose $L_p \approx 7\,\mathrm{nH}$ and $L_r\approx 36\,\mathrm{nH}$, resulting in $\eta\approx0.16$. Owing to the high kinetic inductance of grAl, such values can be achieved while maintaining a compact superconducting loop.

\subsection*{Tuning to the doublet GS}

We first characterize the gate dependence of the resonator
frequency. Starting from a pinched channel, where $f_\text{r}=f_\text{r}^0$ ($V_\mathrm{TG}$ = 1.9 V in Fig.\ref{fig:fig2}a), we tune $V_\text{TG}$ to less positive voltages, progressively accumulating charges in the QD. Charge transitions appear as jumps in the resonance frequency. We focus on two pairs of such transitions: one at high $V_\mathrm{TG}$ (Fig.\ref{fig:fig2}b), where the resonator and the QD are weakly coupled, and one at lower $V_\text{TG}$ and $V_\text{SG}$ (Fig.\ref{fig:fig2}c), where the coupling is stronger. To probe the parity of these transitions, we perform flux-biased resonator spectroscopy at fixed $V_\text{TG}$ values. In the weak tunnel coupling regime, we observe standard $\pi$-junction behavior: the resonator response in the doublet state (middle gate region) disperses less with phase and carries a $\pi$ phase offset relative to the neighboring singlet regions (Fig.\ref{fig:fig2}d,e). However, in this regime, we do not resolve any spin splitting in the doublet state (Fig.\ref{fig:fig2}e). For higher tunnel coupling, by contrast, the doublet response is not accompanied by a $\pi$ phase shift (Fig.\ref{fig:fig2}f,g) \cite{Lu_2025,Arno_spin_2023}. Here, the doublet nature of the middle region is instead revealed by a splitting of the resonance (Fig.\ref{fig:fig2}g), consistent with Eq.\ref{eq:energy_phase_0field} for a doublet GS with $E_D = 1.163$ GHz and $E_\text{SO} = 440$ MHz, a value similar to what has been reported in InAs nanowires \cite{Arno_spin_2023, PitaVidal_2023, Lu_2025}. Both resonator branches remain visible in the flux-biased spectroscopy at zero Zeeman field due to thermal population of the two spin states. In this regime, the large dispersion of the doublet and the sign of $E_D$ suggest that several low-lying orbitals, strongly tunnel-coupled to the leads, contribute to the Josephson energy of the junction.

\subsection*{Interplay of Zeeman and spin-orbit fields}
With $V_\text{TG}$ set to the middle of the spin-split doublet GS, we apply a magnetic field $\bm{B}$ to induce Zeeman splitting.
Adding the Zeeman term to the QD Hamiltonian gives:
\begin{equation}
\label{eq:Hqd_zeeman}
H_\text{QD} = -E_D\cos\varphi\,\bm{\mathbb{I}} + E_\text{SO}\sin\varphi\,\hat{\bm{n}}_\text{SO}\cdot\bm{\sigma} + \frac{1}{2}\bm{E}_Z\cdot\bm{\sigma},
\end{equation}
where $\bm{E}_Z=\mu_B\underline{\textbf{g}}\bm{B}$ is the Zeeman vector, with $\underline{\textbf{g}}$ being the QD g-tensor and $\mu_B$ the Bohr magneton.
At zero field, the spin eigenstates are set by the effective spin-orbit field along $\hat{\bm{n}}_\text{SO}$. We call this the spin-orbit basis. 
Writing $h_\parallel(\varphi) = 2E_\text{SO}\sin\varphi + E_Z\cos\gamma$ and $h_\perp = E_Z\mathrm{sin}\gamma$, in the spin-orbit basis Eq.\ref{eq:Hqd_zeeman} becomes
\begin{equation}
    H_\text{QD} = -E_D\cos\varphi\,\mathbb{I} + \frac{1}{2}\begin{bmatrix}
        h_\parallel(\varphi) & h_\perp\\
        h_\perp & -h_\parallel(\varphi)
    \end{bmatrix},
    \label{eq:Hqd_zeeman_matrix}
\end{equation}
where $\gamma$ is the angle between $\bm{E}_Z$ and $\hat{\bm{n}}_\text{SO}$. The interplay between Zeeman and effective SOI can be probed directly using two-tone spectroscopy, where we drive the spin with a continuous drive tone through the top gate at frequency $f_d$, while probing the resonator with a tone at frequency $f_p$. The spin-flip transition appears when $f_d = f_s$, where $f_s$ follows from Eq.\ref{eq:Hqd_zeeman_matrix}:
\begin{equation}
    hf_\text{s}(\varphi) = \sqrt{\left(2E_\text{SO}\sin\varphi + E_Z\cos\gamma\right)^2 + E_Z^2\sin^2\gamma}\,.
    \label{eq:fs}
\end{equation}
For $\bm{E}_Z||\hat{\bm{n}}_\text{SO}$ ($\gamma = 0^\circ$), $H_\mathrm{QD}$ remains diagonal in the spin-orbit basis, and the Zeeman field only adds a phase-independent offset to the spin dispersion. As a result, when $E_Z>2E_\text{SO}$, $f_s$ oscillates around $E_Z$ once per flux period with the full spin-orbit amplitude ($4E_\text{SO}$), as seen in Fig.\ref{fig:fig3}a. In this regime, the single-tone resonator response retains its zero-field shape. On the other hand, for $\gamma \neq 0$, the spin states mix and the modulation of $f_\mathrm{s}$ with $\varphi_\text{ext}$ is reduced (Fig.\ref{fig:fig3}c,d). This suppression is strongest for $\bm{E}_Z\perp\hat{\bm{n}}_\text{SO}$ ($\gamma = 90^\circ$), where the period of $f_\mathrm{s}(\varphi_\text{ext})$ is halved and the minima lie at $E_Z/h$ (Fig.\ref{fig:fig3}e). The single-tone response reflects the same mixing. To make this explicit, we quantize an effective lumped-element model of the resonator–QD circuit (Supplementary Information). The resulting Hamiltonian reads:
\begin{equation}
\frac{\hat{\mathcal{H}}}{\hbar} = \tilde\omega_r \hat a^\dagger \hat a
+ \frac{1}{2}\left(\omega_s + \chi_c\right)\tau_z
+ \chi_c\,\tau_z \hat a^\dagger \hat a
- g\,\tau_x\left(\hat a + \hat a^\dagger\right),
\label{eq:H_spin_photon}
\end{equation}
where $\omega_s = 2\pi f_\mathrm{s}$ and $\tilde\omega_r/2\pi$ is the resonator frequency including the spin-independent contribution of the dot. $\tau_i$ are the Pauli operators acting on the spin eigenstates at the operating point $\{\varphi_\text{ext},\bm{B}\}$, different from the operators $\sigma_i$ in Eq.\ref{eq:Hqd_zeeman}, which are defined in the fixed spin-orbit basis (Supplementary Information).
The third term in $\hat{\mathcal{H}}$ is the spin-dependent resonator shift that separates the two single-tone branches in Fig.\ref{fig:fig2}g and Fig.\ref{fig:fig3}b,d,f,h. To leading order (Supplementary Information),
\begin{equation}
\hbar\chi_c \simeq -(\eta\varphi_\mathrm{zpf})^2E_\mathrm{SO}\sin\varphi_\mathrm{ext}\cos\vartheta,
\label{eq:chi_c}
\end{equation}
where $\cos\vartheta = h_\parallel(\varphi_\mathrm{ext})/hf_\mathrm{s}$ is the projection of the spin quantization axis on $\hat{\bm{n}}_\mathrm{SO}$, and $\eta\varphi_\mathrm{zpf}\approx 0.13$ is the zero-point phase fluctuation across the QDJJ. At zero field or for $\bm{E}_Z\parallel\hat{\bm{n}}_\mathrm{SO}$, $\cos\vartheta = \pm 1$ and the two branches are separated by the full spin-orbit term, whereas the mixing induced by a non-collinear Zeeman field reduces $\cos\vartheta$ and brings the branches together, as observed in Fig.\ref{fig:fig3}f. A field perpendicular to the chip yields a similar configuration ($\gamma = 95^\circ$), with the halved period of $f_\mathrm{s}$ and nearly merged resonator branches (Fig.\ref{fig:fig3}g,h).

\subsection*{Strong spin--photon coupling}

The last term in Eq.\ref{eq:H_spin_photon} is a transverse spin--photon coupling with:
\begin{equation}
\hbar g \simeq \eta\,\varphi_\mathrm{zpf}\,E_\mathrm{SO}\cos\varphi_\mathrm{ext}\,
\sin\vartheta,
\label{eq:g}
\end{equation}
where $\sin\vartheta = \frac{h_\perp}{hf_\mathrm{s}}$. In the measurements of Fig.\ref{fig:fig3}, $f_\mathrm{s}$ remains well below the resonator frequency ($f_\mathrm{r}$-$f_\mathrm{s}$ > 2.5 GHz), so the transverse term only contributes a dispersive correction smaller than the resonator linewidth. 
Increasing $|\bm{B}|$ raises $E_Z$ and shifts the spin transition
frequency upwards, until $f_\mathrm{s}(\varphi_\mathrm{ext})=f_\mathrm{r}(\varphi_\mathrm{ext})$. At a finite $|\bm{B}|$, sweeping the field component $B_x$ by a few $\mathrm{mT}$ around its mean value tunes the phase across the junction while leaving $E_Z$ essentially unchanged. Both frequencies are modulated by the flux: the spin transition frequency through the spin-orbit term (Eq.\ref{eq:fs}), and the resonator frequency through the flux-dependent Josephson inductance of the QDJJ
(Eq.\ref{eq:res_frequency}). As a result, the two frequencies are equal at specific flux values within each period. At these points, the term $g\,\tau_x(\hat a + \hat a^\dagger)$ in Eq.\ref{eq:H_spin_photon} no longer acts as a small dispersive correction: it hybridizes the spin and a single photon into two states separated by the vacuum Rabi splitting $2g/2\pi$. Among other parameters, Eq.\ref{eq:g} shows that the coupling $g$ scales with the effective spin-orbit energy $E_\mathrm{SO}$ and with $\sin\vartheta$. Since $E_Z \gg 2E_\mathrm{SO}$ at $f_\mathrm{s}(\varphi_\mathrm{ext})=f_\mathrm{r}(\varphi_\mathrm{ext})$, the spin quantization axis essentially follows the Zeeman field, so
that $\sin\vartheta \approx \sin\gamma$ and the coupling is set by the field direction. In the configuration of Fig.\ref{fig:fig4}a, the nearly aligned Zeeman field ($\gamma = 15^\circ$) and the moderate spin-orbit energy ($E_\mathrm{SO}/h = 232$~MHz)
limit the coupling to $g/2\pi \approx 7$ and $9$~MHz at the two resonance points per flux period. The coupling strengths differ due to the presence of a second harmonic in the QD energy phase relation (Supplementary Information). These points appear as small avoided crossings in the resonator response (Fig.\ref{fig:fig4}a). In a different charge configuration
($E_\mathrm{SO}/h = 308$~MHz), we bring the spin into resonance with the field oriented
at $\gamma = 55^\circ$ (Fig.\ref{fig:fig4}b). The larger $E_\mathrm{SO}$ and $\gamma$ together increase the predicted coupling about fourfold, to $g/2\pi \approx 26$ and $39$~MHz at the two anticrossings per flux period  (Fig.\ref{fig:fig4}b,c). A linecut at resonance (Fig.\ref{fig:fig4}c) shows a splitting $2g/2\pi = 76$~MHz, in agreement with the predicted 78 MHz for this anticrossing.
This splitting exceeds both the resonator linewidth, $\kappa/2\pi = 4.2 \pm 0.2$~MHz (Fig.\ref{fig:fig4}d), and the spin linewidth, which we determine by two-tone
spectroscopy away from the resonator. With the spin transition below the resonator, at $|\bm{B}| \approx 250$~mT, we find $\gamma_\mathrm{s}/2\pi = 19.0 \pm 1.5$~MHz (Fig.~\ref{fig:fig4}e), and above it, at $|\bm{B}| \approx 369$~mT,
$\gamma_\mathrm{s}/2\pi = 16.7 \pm 1.2$~MHz (Supplementary Information). The system is therefore in the strong-coupling regime.\\

\section*{Discussion}

Our measurements demonstrate that a planar-Ge QDJJ can host a sizable spin-dependent supercurrent. Across the gate configurations investigated, we extract effective spin–orbit energies $E_\mathrm{SO}$ up to 600 MHz (Supplementary Information), comparable to those reported in InAs nanowires \cite{PitaVidal_2023, Lu_2025, Arno_spin_2023}. We attribute these large values to the ultra-shallow quantum well, where the strong vertical
electric field enhances the Rashba spin–orbit interaction. The circuit design is also crucial for observing this effect: the high kinetic inductance of grAl \cite{Janik_2025, Grunhaupt_2019, Maleeva_2018} enables both a high-impedance resonator and a large participation ratio within a compact RF-SQUID loop. Together, these features enhance the resonator’s sensitivity to the spin-dependent Josephson inductance, allowing the spin splitting to be resolved in the resonator response. Additionally, the field resilience of grAl allows us to tune the spin transition across the resonator frequency. At resonance, we resolve a vacuum Rabi splitting of $2g/2\pi = 76$~MHz, consistent with the 78~MHz predicted by our model, in which all parameters except the flux offset are determined independently. The measured $g$ is larger than the resonator and the spin linewidths, placing the Andreev spin and the resonator in the strong spin--photon coupling regime~\cite{Mi2018, Samkharadze2018, Landig2018, Yu2023}.\\ 
With a sizable effective spin--orbit energy and strong coupling to microwave photons, our platform is promising for hosting  Andreev spin qubits, which would benefit from the weak hyperfine interaction of holes in Ge, and for realizing coupling between distant spins \cite{Borjans2020,PhysRevX.12.021026,Dijkema2025}.

\section*{AI statement}
We used AI tools to assist with writing and editing the text, with deriving parts of the theoretical model, with writing and editing analysis and simulation code, and with generating the schematic in Fig.\ref{fig:fig1}d. The
scientific content, results and interpretations originate from the authors, who verified all AI-assisted content and take full responsibility for the manuscript.

\section*{Data Availability}
All data included in this work will be available at the Institute of Science and Technology Austria repository.\\

\section*{Acknowledgements}

The authors thank the members of the Nanoelectronics group for fruitful discussions and help provided along the project. Furthermore we acknowledge helpful discussions with D. Michel Pino, Rubén Seoane Souto, Maria José Calderón, José Carlos Abadillo-Uriel, Ramón Aguado and Stefano Bosco.
The ISTA research was supported by: the Scientific Service Units of ISTA through resources provided by the MIBA Machine Shop, the Nanofabrication and the Lab Support facility; the Austrian Science Fund (FWF), in whole or in part [grant DOI, e.g. 10.55776/PAT7682124 and 10.55776/PAT5619124]. For open access purposes, the author has applied a CC BY public copyright license to any author accepted manuscript version arising from this submission.\\

\section*{Author contributions}

D.S. and G.F. were responsible for fabricating the devices, conducting measurements, analyzing data and writing the manuscript under the guidance of G.K.. K.W.L. and K.R. collaborated in the development of the design and fabrication recipe for the resonator. K.W.L. developed the field cooling technique. A.O. and G.I. grew the Ge QW.

\section*{Competing interests}
The authors declare no competing interests.

\bibliography{Ge_clean_v2}

\section*{Methods} 

\subsection*{Sample preparation}
\textbf{Heterostructure:} An ultra-shallow Ge/SiGe quantum well grown using low-energy plasma-enhanced chemical vapor deposition was used in the study. The thin $\mathrm{Si}_{0.3}\mathrm{Ge}_{0.7}$ spacer layer thickness varies between $3.5\,\mathrm{nm}$ to $5.5\,\mathrm{nm}$ across the wafer, and is terminated by a $\sim\, 2\mathrm{nm}$ native $\mathrm{SiO_2}$. Growth details are provided in \cite{Valentini_2024}. 
\textbf{Mesa:} All structures were defined using electron beam lithography (EBL). As carriers in the quantum well are accumulated at zero applied gate voltage, we defined a mesa region by removing $40\,\mathrm{nm}$ of the heterostructure with reactive ion etching using a $\mathrm{SF}_6;\mathrm{CHF}_3;\mathrm{O}_2$ plasma. 
\textbf{GrAl contacts:} We then patterned and deposited grAl for the contact region and the ground plane. A $\simeq40\,\mathrm{nm}$ thick grAl film was deposited with a deposition rate of $1.15\,\mathrm{nm/s}$ in two steps at angles $\pm 30^\circ$, similar to Ref.~\cite{Fabris_2026}. An oxygen flow rate of $5.7\,\mathrm{sccm}$ was used, at a load-lock pressure of $2.5\cdot10^{-5}\,\mathrm{mbar}$ in a high-vacuum (HV) evaporator. A standard DMSO liftoff was used to remove metal from unexposed regions.
\textbf{GrAl etching:} The resonator circuit was then patterned and etched using reactive ion etching with a $\mathrm{B Cl_3}\,, \: \mathrm{Cl_2}$ plasma. This was followed by standard DMSO liftoff and cleaning. 
\textbf{NbPt feedline:} A feedline was patterned, $15/3\,\mathrm{nm}$ of Nb/Pt was evaporated and then lifted to define the $\simeq 50\,\Omega$ matched transmission line. 
\textbf{Dielectric growth:} Subsequently, patches for oxide deposition were patterned, and $18\,\mathrm{nm}$ of Al\textsubscript{2}O\textsubscript{3} was deposited with a thermal atomic layer deposition process at 100$^\circ$C. Oxide was then lifted off from unexposed regions. 
\textbf{Gate :} As the final step, we defined the Ti/Pd $3/29\,\mathrm{nm}$ QD gates, using EBL patterning and HV evaporation.

\end{document}